\documentclass[reqno,a4paper,11pt]{amsart}

\usepackage{amsmath,amstext,amsfonts,amsbsy,eucal,amssymb}
\usepackage[latin1]{inputenc}

\numberwithin{equation}{section}

\newtheorem{theorem}{Theorem}[section]
\newtheorem{lemma}[theorem]{Lemma}

\theoremstyle{definition}
\newtheorem{definition}[theorem]{Definition}

\newtheorem{remark}[theorem]{Remark}

\begin{document}

\parskip 4pt
\baselineskip 16pt


\title[On the Laurent property for the Somos-5 equation]
{On the Laurent property for the Somos-5 equation}

\author{Andrei K. Svinin}
\email{svinin@icc.ru}
\address{Matrosov Institute for System Dynamics and Control Theory, Siberian Branch of Russian Academy of Sciences, PO Box 292, 664033 Irkutsk, Russia}
\date{\today}

\begin{abstract}
We consider the Somos-5 recurrence relation in an equivalent form whose parameters are \(H\) and \(\alpha_1\), where \(H\) is the known invariant of the Somos-5 equation written in standard bilinear form. For this form, an analogue of the Laurent property is established, and a sufficient criterion for the integrality of the generated sequences is formulated, generalizing the classical criterion. The proof relies on a certain formalism closely related to the Lax representation for the Somos-5 equation. An explicit example of an integer positive sequence is given.
\end{abstract}

\maketitle

\section*{Introduction}

This paper considers the recurrence relation
\begin{equation}
t_nt_{n+5}=\alpha_1 t_{n+1}t_{n+4}+\alpha_0 t_{n+2}t_{n+3},
\label{887854327}
\end{equation}
known in the literature as Somos-5. Here \(\alpha_0\) and \(\alpha_1\) are assumed to be arbitrary parameters. Any sequence satisfying \eqref{887854327} is uniquely determined by the initial conditions \(t_0,\, t_1,\,t_2,\,t_3,\,t_4\) and the values of the parameters \(\alpha_0\) and \(\alpha_1\).

The Somos-5 equation is a nonlinear fifth-order recurrence relation discovered by Michael Somos in 1989 while studying relations between elliptic functions. Despite its simplicity, this equation possesses a number of interesting properties. One of them is a close connection with elliptic curves. It turns out that every non-singular solution generated by this relation corresponds to a sequence of points \(\mathcal Q+n\cdot \mathcal P\) on some elliptic curve, where \(\mathcal Q\) and \(\mathcal P\) are a pair of fixed points on the elliptic curve, and \(n\cdot \mathcal P\) is the \(n\)-fold multiple of the point \(\mathcal P\) \cite{Davis, Hone2}. In other words, the terms of Somos-5 encode information about multiples of points on an elliptic curve. Iteration of the sequence corresponds to the operation of "point addition" on the curve. In this connection, Somos-5 is regarded as a potential object related to elliptic curve cryptography.

It should be noted that the sequences generated by the Somos-5 equation find applications in the theory of integrable systems, combinatorics (in particular, in the theory of cluster algebras), and mathematical physics \cite{Buchholz, Eager, Fordy}.

A key property of equation \eqref{887854327} is that it possesses the Laurent property.

\begin{theorem}[\cite{Fomin}]
\label{564309}
Let \(\left(t_n\right)_{n\in \mathbb Z}\) be a solution of equation \eqref{887854327}. Then
\[
t_n\in S\big[t_0^{\pm 1},\, t_1^{\pm 1},\,t_2^{\pm 1},\,t_3^{\pm 1},\,t_4^{\pm 1}\big]\quad \forall n\in\mathbb Z,
\]
where \(S:=\mathbb Z \big[\alpha_0,\, \alpha_1\big]\).
\end{theorem}
Here \(S\big[t_0^{\pm 1},\, t_1^{\pm 1},\,t_2^{\pm 1},\,t_3^{\pm 1},\,t_4^{\pm 1}\big]\) denotes the ring of Laurent polynomials with coefficients from \(S\).

The Laurent property for the Somos-5 equation was proved by Fomin and Zelevinsky within the framework of cluster algebra theory \cite{Fomin}. In fact, it was established for an infinite family of binomial Gale--Robinson recurrence relations
\[
t_{n}t_{n+N}=\alpha t_{n+a}t_{n+N-a}+\beta t_{n+c}t_{n+N-c},
\]
where \(N\geq 4\) and \(1\leq a<c\leq \left\lfloor N/2 \right\rfloor\).

Theorem \ref{564309} provides a sufficient criterion for the integrality of a sequence generated by relation \eqref{887854327}. Indeed, let
\[
t_j\in\{-1, 1\},\quad j=0,\, 1,\, 2,\, 3,\, 4.
\]
Then by Theorem \ref{564309} we have \(t_n\in \mathbb Z \big[\alpha_0,\, \alpha_1\big]\; \forall n\in\mathbb Z\). Consequently, the integrality of the parameters \(\alpha_0\) and \(\alpha_1\) is sufficient for the integrality of the sequence \(\left(t_n\right)\) generated by equation \eqref{887854327}.

Thus, the Somos-5 equation under certain conditions can serve as a generator of integer sequences. The choice of a sequence consists of two steps. In the first step, a set of signs of the initial conditions \(t_j=\pm 1\) is chosen. Note that by virtue of the homogeneity of relation \eqref{887854327}, without loss of generality we may set \(t_0=1\). In the second step, integer values of the parameters \(\alpha_0\) and \(\alpha_1\) are chosen. With such a choice, the recurrence relation \eqref{887854327} is guaranteed to generate an integer sequence. If, in addition, all initial data are positive, then all terms of the sequence are also positive.

The goal of this paper is to extend the class of integer sequences generated by relation \eqref{887854327}. In the next section, an equivalent form of the Somos-5 equation is written out, in which the parameters are the pair \((H,\alpha_1)\); here \(H\) coincides with the value of the well-known invariant of the Somos-5 equation. As will be shown, the equivalent equation, while more cumbersome than \eqref{887854327}, nevertheless has a certain advantage over this standard form. For the indicated recurrence, an analogue of the Laurent property is formulated. As a result, Theorem \ref{98543209} on this property is formulated, and the remaining part of the paper is devoted to its proof. The proof relies on the Lax representation formalism for the Somos-5 equation. In Section \ref{764987}, this representation is written out explicitly for relation \eqref{887854327}; obviously, it is also applicable to the equivalent equation. In Section \ref{67543098}, the equation of the elliptic curve associated with an arbitrary solution of the Somos-5 equation is written out. In Section \ref{754321000}, two lemmas related to the Lax representation and used in the proof of Theorem \ref{98543209} are presented. Section \ref{564329000} is devoted to the proof of Theorem \ref{98543209}. In Section \ref{564320987}, we give an example of a sequence whose integrality is guaranteed only by Theorem \ref{98543209}.

\section{An Equation Equivalent to Somos-5}

\begin{definition}
We call a sequence \(\left(t_n\right)\) non-singular provided that \(t_n\neq 0\; \forall n\in\mathbb Z\).
\end{definition}
\begin{lemma}[\cite{Hone2}]
For any non-singular sequence \(\left(t_n\right)_{n\in\mathbb Z}\), the function
\begin{equation}
H=\frac{t_nt_{n+3}}{t_{n+1}t_{n+2}}+\frac{t_{n+1}t_{n+4}}{t_{n+2}t_{n+3}}+\alpha_1\left(\frac{t_{n+1}t_{n+2}}{t_nt_{n+3}}+\frac{t_{n+2}t_{n+3}}{t_{n+1}t_{n+4}}\right)+\alpha_0 \frac{t_{n+2}^2}{t_nt_{n+4}}
\label{0945321}
\end{equation}
is independent of \(n\), that is, it is an invariant of the Somos-5 equation \eqref{887854327}.
\end{lemma}

We introduce variables \(\{u_j : j\in\mathbb Z\}\) by the relation
\begin{equation}
u_j=\frac{t_jt_{j+3}}{t_{j+1}t_{j+2}}.
\label{896543777}
\end{equation}
In these variables, expression \eqref{0945321} is written as
\begin{equation}
H=u_n+u_{n+1}+\alpha_1\left(\frac{1}{u_n}+\frac{1}{u_{n+1}}\right)+\alpha_0 \frac{1}{u_nu_{n+1}}.
\label{89765430}
\end{equation}

We use the invariant \eqref{0945321} to rewrite the Somos-5 equation in an equivalent form.
\begin{lemma}
\label{6753420}
The recurrence relation
\begin{align}
&t_nt_{n+3}^2t_{n+4}+t_{n+1}t_{n+2}^2t_{n+5}+t_{n+1}^2t_{n+4}^2 \notag \\
&\qquad -t_{n+1}t_{n+2}t_{n+3}t_{n+4} H+\alpha_1 t^2_{n+2}t^2_{n+3}=0
\label{7675322}
\end{align}
is equivalent to the Somos-5 equation (\ref{887854327}).
\end{lemma}
\begin{proof}
It is easy to verify that substituting expression \eqref{0945321} for \(H\) into \eqref{7675322} leads to the standard form \eqref{887854327} of Somos-5. By direct computation one can show that the expression
\begin{align}
\alpha_0&= u_nu_{n+1}\left(H-u_n-u_{n+1}\right)-\left(u_n+u_{n+1}\right)\alpha_1 \notag \\
&= \frac{t_nt_{n+4}}{t_{n+2}^2}\left(H-\frac{t_nt_{n+3}}{t_{n+1}t_{n+2}}-\frac{t_{n+1}t_{n+4}}{t_{n+2}t_{n+3}}\right)-\left(\frac{t_nt_{n+3}}{t_{n+1}t_{n+2}}+\frac{t_{n+1}t_{n+4}}{t_{n+2}t_{n+3}}\right)\alpha_1
\label{7856432000}
\end{align}
represents an invariant for equation \eqref{7675322}. Substituting this expression into \eqref{887854327} leads to recurrence \eqref{7675322}.
\end{proof}
Note that \(H\) in \eqref{7675322} acts as a parameter. Therefore, the value of \(H\) here is specified rather than computed. However, the value of the invariant \(\alpha_0\) is computed by formula \eqref{7856432000}.

The main theorem proved in this paper is formulated as follows.
\begin{theorem}
\label{98543209}
For recurrence \eqref{7675322}, we have
\begin{equation}
t_n\in\tilde{\mathcal R}:=\tilde S\big[t_1^{\pm 1}, t_2^{\pm 1}, t_3^{\pm 1}\big],
\label{65209876}
\end{equation}
where \(\tilde S:=\mathbb{Z} \big[\alpha_1,\, H,\, t_0,\, t_4\big]\).
\end{theorem}

This theorem provides a sufficient criterion for the integrality of sequences generated by the Somos-5 equation. Let
\[
t_j\in\{-1, 1\},\quad j=1,\, 2,\, 3,
\]
and let the quantities \(t_0\), \(t_4\), \(\alpha_1\), and \(H\) be integers. Then by Theorem \ref{98543209} all \(t_n\) are integers.

Since the invariants are independent of \(n\), their values can be computed at \(n=0\). Note that
\begin{equation}
\alpha_0= \frac{t_0t_{4}}{t_{2}^2}\left(H-\frac{t_0t_{3}}{t_{1}t_{2}}-\frac{t_{1}t_{4}}{t_{2}t_{3}}\right)-\left(\frac{t_0t_{3}}{t_{1}t_{2}}+\frac{t_{1}t_{4}}{t_{2}t_{3}}\right)\alpha_1 \in \tilde{\mathcal R}.
\label{78654309}
\end{equation}

In the next section, the Lax representation is written out --- a matrix relation generating the Somos-5 equation. It is precisely this representation that underlies the proof of Theorem \ref{98543209}.

\section{Lax Representation for the Somos-5 Equation}
\label{764987}

We introduce a pair of matrices
\[
L_n(x)=\begin{pmatrix}
P_n(x) & R_n(x) \\
Q_n(x) & -P_n(x)
\end{pmatrix},\quad
M_n(x)=\begin{pmatrix}
1 & u_n x \\
1 & 0
\end{pmatrix},
\]
where
\[
P_n(x)=1+p_n x,\quad Q_n(x)=2+q_n x,\quad R_n(x)=r_{1, n} x+r_{2, n} x^2,
\]
and require the equality
\begin{equation}
L_nM_n=M_nL_{n+1}\quad \forall n\in\mathbb Z.
\label{5643987}
\end{equation}
Here \(x\) is a formal parameter in the generating relation.

\begin{lemma}
\label{8745321}
The Somos-5 equation admits the Lax representation \eqref{5643987} with coefficients
\begin{equation}
p_n=u_{n}+u_{n+1}+\frac{\alpha_1}{u_n}-\frac{\alpha_0+\alpha_1 u_n}{u_nu_{n+1}},\quad
q_n=2u_{n+1}+2\frac{\alpha_1}{u_n},
\label{78652210}
\end{equation}
\begin{equation}
r_{1, n}=2\frac{\alpha_0+\alpha_1 u_n}{u_nu_{n+1}},\quad
r_{2, n}=2\frac{\alpha_0+\alpha_1 u_n}{u_{n+1}}+2\alpha_1.
\label{7860}
\end{equation}
\end{lemma}
\begin{proof}
The assertion of the lemma is verified by direct substitution. Namely, it suffices to verify the validity of the equalities
\begin{equation}
p_{n+1}=q_n-p_n,\quad q_{n+1}=\frac{r_{2, n}}{u_n},\quad r_{1, n+1}=2u_n,\quad r_{2, n+1}=u_nq_n,
\label{78654390}
\end{equation}
which are the coordinate form of the matrix equality \eqref{5643987}. Note that these equalities, in turn, are equivalent to the relations
\begin{equation}
P_{n+1}=Q_n-P_n,\quad Q_{n+1}=\frac{2P_n-Q_n+R_n}{u_nx},\quad R_{n+1}=u_nx Q_n,
\label{675321}
\end{equation}
which follow directly from \eqref{5643987}.
System \eqref{78654390} reduces to the single equation
\[
u_nu_{n+1}u_{n+2}=\alpha_0+\alpha_1u_{n+1}.
\]
After substituting \eqref{896543777}, it takes the standard form of the Somos-5 equation \eqref{887854327}.
\end{proof}
\begin{remark}
Lemma \ref{8745321} implements an embedding of the Somos-5 equation into the so-called discrete Mumford dynamical system in the case \(g=1\) \cite{Hone1}.
It is important that from relations \eqref{78652210} and \eqref{7860} it follows that
\begin{equation}
u_n=p_n-\frac{q_n}{2}+\frac{r_{1, n}}{2}.
\label{67532777771}
\end{equation}
It turns out that this relation is necessary for the given embedding. For arbitrary \(g\ge 1\), the discrete Mumford dynamical system is defined by relations \eqref{675321}, where
\[
P_n(x)=1+\sum_{j=1}^g p_{j, n} x^j,\quad Q_n(x)=2+\sum_{j=1}^g q_{j, n} x^j x,\quad R_n(x)=\sum_{j=1}^{g+1} r_{j, n} x^j.
\]
Here \eqref{67532777771} is a definition rather than a relation.
\end{remark}

Lemma \ref{8745321} allows one to construct a Lax representation also for the equivalent recurrence \eqref{7675322}. At the same time, the following fact is sufficient for the proof of Theorem \ref{98543209}.

\begin{lemma}
\label{564309876}
According to \eqref{78652210}, \eqref{7860}, and \eqref{89765430}, the following equalities hold:
\[
q_n-p_n=-2u_n+H,\quad
\frac{q_n}{2}=u_{n+1}+\frac{\alpha_1}{u_n}.
\]
\end{lemma}

Hence it follows that
\begin{equation}
q_0-p_0=-2\frac{t_0t_3}{t_1t_2}+H\in \tilde{\mathcal R},\quad
\frac{q_0}{2}=\frac{t_1}{t_0}\frac{t_0t_4+\alpha_1t_2^2}{t_2t_3}\in \frac{\tilde{\mathcal R}}{t_0}.
\label{9032}
\end{equation}
\begin{remark}
The symbol \(\tilde{\mathcal R}/t_0\) here denotes the set of Laurent polynomials belonging to the ring \(\tilde{\mathcal R}\) divided by \(t_0\). Similar notation is used below: by \(t_0^k\tilde{\mathcal R}\) we denote the set of Laurent polynomials from \(\tilde{\mathcal R}\) multiplied by \(t_0^k\), where \(k\) is an arbitrary integer.
\end{remark}

\section{Characteristic Equation}
\label{67543098}

We write the characteristic equation
\begin{equation}
\det \left(y\, I+L_n\right)=y^2-P^2_n-Q_nR_n=0,
\label{9039992}
\end{equation}
corresponding to the Lax equation \eqref{5643987}. By virtue of \eqref{5643987}, the matrix \(L_n\) is similar to the matrix \(L_m\) for any \(n, m\in \mathbb Z\). Consequently, the quantity \(f_n:=P^2_n+Q_nR_n\) is independent of \(n\), and we shall write it without the lower index. A computation using \eqref{78652210} and \eqref{7860} gives
\[
\begin{aligned}
f&=1+2H x+\chi x^2+4 Jx^3 \\
&=\left(1+Hx\right)^2+4x^2\left(\alpha_1+J\,x\right),
\end{aligned}
\]
where \(J:=\alpha_0+\alpha_1 H\) and \(\chi:=H^2+4\alpha_1\). Thus, the characteristic equation \eqref{9039992} is written in the form of the elliptic curve equation
\begin{equation}
y^2=\left(1+Hx\right)^2+4x^2\left(\alpha_1+J\,x\right).
\label{9039999927777}
\end{equation}
Here \(y\) becomes a two-valued function on the elliptic curve. Without loss of generality, we may choose the positive branch of this function. One can compute the following:
\[
y=1+H x+2\alpha_1 x^2+2\alpha_0 x^3-2\left(H\alpha_0+\alpha_1^2\right)x^4+O(x^5).
\]

The curve \eqref{9039999927777} is given in cubic Weierstrass form. The substitution
\[
x=\frac{3X-\chi}{12 J},\quad y= -\frac{Y}{8 J}
\]
reduces it to the canonical Weierstrass form
\begin{equation}
Y^2=4X^3-g_2X-g_3,
\label{78643}
\end{equation}
where
\[
g_2=\frac{4\chi^2}{3}-32H\,J,\quad
g_3=-\frac{8\chi^3}{27}+\frac{32}{3}H\,J\chi-64J^2.
\]
The discriminant and \(j\)-invariant of the curve have the following form:
\[
\begin{aligned}
\Delta&:=g_2^3-27g_3^2 \\
&= -1024 J^2(\chi^3-H^2\chi^2-36 J H\chi +32 J H^3+108 J^2)
\end{aligned}
\]
and
\[
\begin{aligned}
j&:=1728\frac{g_2^3}{\Delta} \\
&=-\frac{4}{J^2}\frac{\left(\chi^2-24 H J\right)^3}{\chi^3-H^2\chi^2-36 H\, J\, \chi +32 J\, H^3+108 J^2}.
\end{aligned}
\]
Thus, every sequence generated by the Somos-5 equation or the equivalent equation \eqref{7675322} corresponds to some elliptic curve whose equation follows from the characteristic equation \eqref{9039992}.
\begin{remark}
Note that, up to reparametrization, the equation of the elliptic curve \eqref{78643} coincides with the equation presented in \cite{Hone2}. However, in \cite{Hone2} this relation is derived not from the Lax equation but from the expression for the invariant \(H\).
\end{remark}

\section{Two Lemmas Related to the Lax Representation}
\label{754321000}

The following lemma plays a key role in the proof of Theorem \ref{98543209}.

\begin{lemma}[\cite{Hone1}]
According to \eqref{675321} and \eqref{9039992}, the following equality holds:
\begin{equation}
\left(y+P_n\right)\left(y+P_{n+1}\right)=Q_n\left(y+P_{n+1}\right)+u_n x Q_n Q_{n+1}.
\label{933392}
\end{equation}
\end{lemma}
Note that equality \eqref{933392} admits the form
\begin{equation}
F_nF_{n+1}=F_{n+1}+u_nx,
\label{5643209}
\end{equation}
where
\begin{equation}
F_n:=\frac{y+P_n}{Q_n}.
\label{5333339}
\end{equation}
Note that for any \(n\in \mathbb Z\) the function \(F_n\) is representable as a series:
\[
F_n=1-\sum_{j\geq 1} (-1)^j h_{j, n} x^j
\]
and is an algebraic function on the elliptic curve defined by the cubic \eqref{9039999927777}.

We set
\[
\mathcal H_n=1-F_n=\sum_{j\geq 1} (-1)^j h_{j, n} x^j.
\]
\begin{lemma}
\label{763429086}
For any \(n\in\mathbb Z\), the series \(\mathcal H_n\) satisfies the quadratic equation
\begin{equation}
Q_n \mathcal H_n^2+2\left(P_n-Q_n\right)\mathcal H_n-2P_n+Q_n-R_n=0.
\label{944448}
\end{equation}
\end{lemma}
\begin{proof}
By definition \eqref{5333339} we have \(F_n=\left(y+P_n\right)/Q_n\), where \(y\) satisfies the characteristic equation \eqref{9039992}:
Substituting \(y=Q_nF_n-P_n\) into this equality, we obtain
\[
\left(Q_nF_n-P_n\right)^2=P_n^2+Q_nR_n\Longrightarrow Q_nF_n^2-2P_nF_n-R_n=0..
\]
Substituting \(F_n=1-\mathcal H_n\) and collecting like terms, we obtain
\[
Q_n\left(1-\mathcal H_n\right)^2-2P_n\left(1-\mathcal H_n\right)-R_n=0.
\]
This relation reduces to \eqref{944448}.
\end{proof}

Relation \eqref{5643209} can be rewritten as
\[
F_n=1+\frac{u_nx}{F_{n+1}},
\]
whence we obtain the representation
\begin{equation}
F_n=1+\frac{u_n x}{1+\displaystyle{\frac{u_{n+1} x}{1+\displaystyle{\frac{u_{n+2} x}{1+\cdots}}}}}.
\label{94444000008}
\end{equation}
From this, in particular, we obtain
\[
h_{1, n}=u_n,\quad h_{2, n}=u_nu_{n+1},\quad h_{3, n}=u_nu_{n+1}\left(u_{n+1}+u_{n+2}\right),\ldots
\]
In what follows, relations \eqref{944448} and \eqref{94444000008} are considered only at \(n=0\). We denote \(h_{j, 0}=h_j\).
For example,
\begin{equation}
h_1=u_0=\frac{t_0t_3}{t_1t_2},\quad h_2=u_0u_1=\frac{t_0t_4}{t_2^2}.
\label{900098}
\end{equation}
From \eqref{900098} it follows that
\begin{equation}
h_1,\, h_2\in t_0 \tilde{\mathcal{R}}.
\label{5643209777}
\end{equation}

\section{Proof of Theorem \ref{98543209}}
\label{564329000}


Define the sequence \(\left(\Delta_k\right)_{k\geq 1}\) by means of Hankel matrix determinants:
\[
\Delta_{2k-1}=\det \left(h_{n+m-1}\right)_{n, m=1,\ldots, k}\quad\text{and}\quad\Delta_{2k}=\det \left(h_{n+m}\right)_{n, m=1,\ldots, k}.
\]
This defines the mapping \(\left(h_j\right)_{j\ge 1}\mapsto \left(\Delta_j\right)_{j\ge 1}\).
\begin{lemma}
\label{66654320987}
\cite{Hone1}
The relations
\begin{equation}
t_{2k}=t_0\left(\frac{t_2}{t_0}\right)^k\Delta_{2k-2}\;\;\mbox{and}\;\; t_{2k+1}=\frac{t_0t_1}{t_2}\left(\frac{t_2}{t_0}\right)^{k+1}\Delta_{2k-1}\quad \forall k\geq 0
\label{986453}
\end{equation}
are identities.
\end{lemma}
In order for the formulas in \eqref{986453} to be valid for all values \(k\geq 0\), one should formally set \(\Delta_{-2}=\Delta_{-1}=\Delta_0=1\).

To prove Theorem \ref{98543209}, we use the fact that, by virtue of Lemma \ref{763429086}, the sequence \((h_n)_{n\geq 1}\) satisfies a relation of the form
\begin{equation}
h_k=\left(q_0-p_0\right)h_{k-1}+\sum_{j=1}^{k-1}h_jh_{k-j}-\frac{q_0}{2} \sum_{j=1}^{k-2}h_jh_{k-j-1},\quad k\geq 3,
\label{6654230986}
\end{equation}
where it is assumed that the pair of initial values \(\left(h_1, h_2\right)\) is given by relation (\ref{900098}).
\begin{lemma}
\label{4321000}
For any \(k\geq 1\),
\begin{equation}
h_k\in t_0\tilde{\mathcal{R}}.
\label{66336}
\end{equation}
\end{lemma}
\begin{proof}
The proof is by induction. For \(k=1,2\) the assertion follows from \eqref{900098}. This is the base of the induction. Recall that a consequence of Lemma \ref{564309876} is \(q_0-p_0\in \tilde{\mathcal{R}}\) and \(q_0/2\in \tilde{\mathcal{R}}/t_0\) (formula \eqref{9032}).

Assume that
\[
h_j\in t_0\tilde{\mathcal{R}}\quad \forall j<k.
\]
Divide the right-hand side of recurrence relation \eqref{6654230986} into three terms. We obtain
\begin{equation}
\left(q_0-p_0\right)h_{k-1}\in t_0\tilde{\mathcal{R}},\quad \sum_{j=1}^{k-1}h_jh_{k-j}\in t_0^2\tilde{\mathcal{R}},\quad \frac{q_0}{2} \sum_{j=1}^{k-2}h_jh_{k-j-1}\in t_0\tilde{\mathcal{R}}.
\label{6653336}
\end{equation}
From \eqref{6654230986} and \eqref{6653336} it follows that \(h_k\in t_0\tilde{\mathcal{R}}\).
\end{proof}
Since the Hankel determinants \(\Delta_{2k-1}\) and \(\Delta_{2k}\) are homogeneous polynomials in \(h_j\) of degree \(k\), from \eqref{66336} it follows that
\[
\Delta_{2k-1 },\; \Delta_{2k}\in t_0^k \tilde{\mathcal{R}}\quad \forall k\geq 1.
\]

Using (\ref{986453}), we obtain that
\(
t_n\in\tilde{\mathcal{R}}\quad \forall n\geq 0.
\)
To prove the theorem completely, it remains to show that \(t_{-n}\in\tilde{\mathcal{R}}\quad \forall n\geq 1\).

For this, one can use the symmetry of the Somos-5 equation or of the equivalent equation:
\[
t^{*}_{n}= t_{-n+4}
\]
and use the arguments given above. Thus, Theorem \ref{98543209} can be considered proved.

\section{Example of an Integer Sequence}
\label{564320987}

In this section, an example of a sequence is given whose integrality is guaranteed by Theorem \ref{98543209}.

A few words should be said about the positivity property of the sequence:
\begin{equation}
t_n>0\quad \forall n\in\mathbb Z.
\label{675432}
\end{equation}
If the initial data are positive, then a sufficient condition for \eqref{675432} to hold is the positivity of the coefficients \(\alpha_0\) and \(\alpha_1\), which follows directly from \eqref{887854327} by induction. However, \(\alpha_0\) is not specified but computed by formula \eqref{78654309}, or, in other words,
\begin{equation}
\alpha_0=\delta_1-\delta_2,
\label{6543999}
\end{equation}
where
\[
\delta_1=\frac{t_0t_{4}}{t_{2}^2}H,\quad
\delta_2=\frac{t_0t_{4}}{t_{2}^2}\left(\frac{t_0t_{3}}{t_{1}t_{2}}+\frac{t_{1}t_{4}}{t_{2}t_{3}}\right)+\left(\frac{t_0t_{3}}{t_{1}t_{2}}+\frac{t_{1}t_{4}}{t_{2}t_{3}}\right)\alpha_1.
\]
Therefore, to guarantee a positive sequence, it is sufficient to impose the condition \(\delta_1>\delta_2\).

Let us give a numerical example. Set \(t_j=1\) for \(j=1,2,3\), \(\left(t_0,t_4\right)=\left(5,6\right)\), and \(\left(H,\alpha_1\right)=\left(12,1\right)\). The value of \(\alpha_0\) computed by formula \eqref{6543999} equals \(49\). Theorem \ref{564309} is not applicable, since \(t_0=5\) and \(t_4=6\) do not belong to \(\{-1,1\}\), and therefore does not guarantee the integrality of the corresponding sequence generated by relation \eqref{887854327}. Theorem \ref{98543209}, on the contrary, ensures such integrality. Since all terms of the sequence are positive, none of them is zero, and hence the sequence is non-singular. Note that if, with the same \(t_0,t_1,t_2,t_3,t_4\) and \(\alpha_1\), one takes an arbitrary \(H\ge 12\), then by virtue of \eqref{6543999} and the positivity of the initial data one obtains an integer positive sequence. Below, Table \ref{666543} is given with numerical values of some terms of the sequence generated by the Somos-5 equation with the above-mentioned data. For this sequence, \(\Delta= 496172941312\), i.e., the corresponding elliptic curve is non-degenerate.
The sequence \(\left(h_k\right)_{k\ge 0}\) for this example is defined by relations of the form
\[
h_k=3h_{k-1}+\sum_{j=1}^{k-1}h_jh_{k-j}-\frac{31}{5} \sum_{j=1}^{k-2}h_jh_{k-j-1},\;\; k\geq 3,
\]
with initial data \(\left(h_1, h_2\right)=\left(5, 30\right)\).
Table \ref{7777777} gives several first terms of the sequences \(\left(h_k\right)_{k\ge 1}\) and \(\left(\Delta_k\right)_{k\ge 1}\). By virtue of \eqref{986453}, the values of the sequence \(\left(t_n\right)_{n\ge 0}\) generated by the Somos-5 equation are determined by the formulas
\[
t_{2k}=\frac{\Delta_{2k-2}}{5^{k-1}},\quad t_{2k+1}=\frac{\Delta_{2k-1}}{5^{k}}.
\]
\begin{table}[h]
\centering
\caption{Some values of \(t_n\)}
\label{666543}
\begin{tabular}{c|cccccccc}
\(n\) & 4 & 5 & 6 & 7 & 8 & 9 & 10  \\ \hline
\(t_n\) & 6 & 11 & 305 & 3 539 & 185 629 & 9 155 379 & 3 180 227 374  \\
\end{tabular}
\end{table}
\begin{table}[h]
\centering
\caption{Some values of \(h_k\) and \(\Delta_k\)}
\label{7777777}
\begin{tabular}{c|cccccccc}
\(k\) & 1 & 2 & 3 & 4 & 5 & 6 & 7  \\ \hline
\(h_k\) & 5 & 30 & 235 & 2 095 & 21 185 & 282 730 & 3 496 035  \\
\(\Delta_k\) & 5 & 30 & 275 & 7 625 & 442 375 & 23 203 625 & 5 722 111 875  \\
\end{tabular}
\end{table}

\section*{Acknowledgements}

This work was carried out within the framework of  the state assignment of the Ministry of Education
and Science of the Russian Federation on the project No.  126021217175-3.

\end{document}